# Malware Family Classification, Temporal Robustness, and Multi-Label Capability Detection on the MABEL Benchmark

Erick-Andrei TUDOR and Stelian SPÎNU

***Abstract*—We investigate automated malware family classification by applying supervised learning to static features from Windows Portable Executable (PE) binaries. Evaluating over 82,000 samples across 400+ families in the condensed MABEL v2.10 corpus, we address three literature challenges: experimental bias and leakage, label noise, and concept drift. First, we train and tune thirteen classifiers via Optuna’s Tree-structured Parzen Estimator under a strict anti-leakage protocol; gradient-boosted trees lead, with XGBoost achieving 0.9504 accuracy and 0.9502 weighted F1, while SHAP reveals convergence on core structural features. Second, enforcing the TESSERACT temporal split (training ≤ 2020, testing on 2021–2023 without retraining), we demonstrate that random partitions inflate operational metrics: XGBoost’s weighted F1 falls by ~18 points and linear or distance-based models collapse, driven primarily by the rapid rise of unseen families. Third, we reframe the problem as multi-label capability detection across 12 MITRE ATT&CK and YARA behaviors. Here, XGBoost achieves 0.0106 Hamming loss and 0.9140 subset accuracy, maintaining nearly identical accuracy on novel families where family classifiers fail.**

***Index Terms*—concept drift, MABEL, machine learning, malware classification, multi-label capability detection, SHAP, static analysis, TESSERACT.**

## I. INTRODUCTION

Cybersecurity has evolved over the last two decades from a niche topic into a strategic domain with major economic and geopolitical implications. Among contemporary threats, malicious software—generically termed malware—remains the most widespread and dynamic vector, spanning worms, trojans, ransomware, information stealers, remote access trojans (RAT), cryptominers, and advanced persistent threats, each with distinct propagation, persistence, and anti-analysis mechanisms [1-2].

The daily volume of newly discovered malware makes manual analysis infeasible. Public repositories such as vx-underground [3] collect thousands of fresh samples per day, and the true figure, including privately observed telemetry, is substantially larger. Automated classification, clustering, and triage of samples is therefore no longer an academic abstraction but an operational necessity for security operation centers (SOC), incident-response teams, and antivirus vendors.

The historical signature-based paradigm—short byte sequences or cryptographic hashes that uniquely identify a sample—is robust on known samples but suffers from two fundamental limitations: it cannot detect unknown (zero-day) variants, since any minor change introduced by a polymorphic packer or a manual mutation invalidates the signature [1], and signature-database maintenance becomes unsustainable as volume grows. These limitations motivated a progressive shift toward machine learning, which learns statistical models from large labeled collections and generalizes to unseen variants [4-5]. Contemporary research follows two complementary directions: (i) binary detection (malicious vs. benign), exemplified by EMBER [4] and SOREL-20M [5]; and (ii) family classification (assigning a known-malicious sample to its specific family, e.g., Emotet, TrickBot, REvil), the task addressed here.

Family classification is harder than binary detection: it involves tens or hundreds of strongly imbalanced classes, fuzzy semantic boundaries between related families, and a continuously evolving taxonomy [6]. Three challenges recur in the literature and constitute the thematic axes of this work.

### *A. Information Leakage and Experimental Bias*

Early studies often reported F1 scores above 99% that later proved inflated by systematic errors. Within TESSERACT, Pendlebury et al. [7] identify spatial bias (train/test distributions that do not reflect realistic deployment) and temporal bias (partitioning that lets future information influence training); correcting these can reduce the measured F1 by up to 50% [7]. Pipeline data leakage, documented by Kaufman et al. [8], compounds the problem when statistics learned over the whole dataset (medians, frequency encodings, scaling parameters) contaminate evaluation.

### *B. Label Quality and Taxonomic Ambiguity*

Many public datasets derive labels from multi-vendor antivirus consensus, but vendors name the same sample differently and label noise can exceed 50–75% for some families. Through the expert-verified MOTIF dataset, Joyce et al. [6] showed empirically that a significant share of reported performance is attributable to overfitting on noisy labels rather than genuine generalization.

### *C. Model Aging and Concept Drift*

Concept drift is the progressive degradation of a model trained on historical data as the contemporary malware distribution diverges from it. Chen et al. [9] showed that an Android malware classifier trained on one year of data can

E.-A. TUDOR is with the Military Technical Academy “Ferdinand I”, Bucharest, Romania (e-mail: tudorerick07@gmail.com).

S. SPÎNU is with the Military Technical Academy “Ferdinand I”, Bucharest, Romania (e-mail: stelian.spinu@mta.ro).

Source code and experimental notebooks are available at https://github.com/tzero-byte/ML-Malware-Analysis/.

see its F1 fall from 0.99 to 0.76 within six months of deployment; such degradation often passes unnoticed because the operator has no built-in early-warning signal—precisely the problem that Jordaney et al. [10] address with the Transcend conformal-evaluation framework, which detects classifier aging before accuracy collapses. TESSERACT [7] redesigns the evaluation methodology to measure temporal robustness explicitly, while datasets such as BODMAS [11] supply timestamped, family-labeled recent samples that make drift studies possible.

### *D. Objectives and Contributions*

The general objective is to build and systematically evaluate a reproducible, leakage-free malware family-classification pipeline that rigorously follows recent methodological recommendations, decomposed into three specific objectives:

**Objective 1—Family classification:** train, tune, and evaluate a heterogeneous ensemble of supervised classifiers on `MABEL_CONDENSED` under a protocol that excludes train–test leakage by construction [7-8].

**Objective 2—Model aging:** quantify performance degradation as a function of the temporal distance between training and evaluation, following the TESSERACT protocol [7], to estimate the operational lifetime of each model type.

**Objective 3—Multi-label capability detection:** simultaneously predict the behavioral capabilities of a sample (derived from MITRE ATT&CK [12] and categorized YARA rules) from the same structural PE features, with multi-label-specific metrics.

In summary, this paper makes **four main contributions**: **(1)** an open-source, leakage-free evaluation pipeline tailored to `MABEL_CONDENSED`; **(2)** the empirical identification and removal of indirect pipeline leakage from Malware Behavior Catalog (MBC) capability columns via SHAP; **(3)** the first TESSERACT-style temporal robustness benchmark on multi-class PE family classification, quantifying model aging across 2021–2023; and **(4)** a multi-label capability reformulation that maintains over 88% subset accuracy on unseen malware families where family classifiers fail.

The remainder of the paper is organized as follows. Section II reviews background and related work. Section III describes the dataset, the anti-leakage pipeline, the classifiers, and hyperparameter optimization. Section IV reports family-classification results and SHAP-based interpretation. Section V analyzes model aging and concept drift. Section VI presents multi-label capability detection. Section VII concludes.

## II. BACKGROUND AND RELATED WORK

Trust in reported malware-classification results depends on both the soundness of the experimental protocol and the realism of the threat model. Three strands of prior work frame this study.

### *A. Malware Analysis Paradigms*

Malware analysis seeks to understand the structure and behavior of a malicious program in order to detect, classify, and neutralize it. The classical literature [13] divides the techniques into two principal paradigms—static and dynamic analysis—and a third, hybrid analysis, that combines them. The choice of paradigm is decisive in any automated-classification study, because the nature of the extracted features determines both a model’s strengths and the evasion techniques to which it is vulnerable [1], [14].

Static analysis inspects headers and the section table, disassembles machine code, examines API imports/exports, extracts printable strings, computes per-section entropy for packing detection [1], and uses fuzzy hashing for similarity [15]. Its appeal is cost: it scales to millions of samples per day with second-level latency. Its weakness is that packing, obfuscation, code virtualization, and self-modifying code can hide almost all semantics—the code visible to a static inspector belongs to the unpacker, not the payload [1]. Moser et al. [14] further proved that certain program properties cannot be decided purely statically, so any static technique can in principle be evaded by a sufficiently motivated attacker. Despite this, static analysis remains the backbone of large-scale triage because its cost–benefit trade-off is overwhelmingly favorable.

Dynamic analysis executes the sample in an instrumented sandbox and records system/API calls, file and registry changes, and network traffic; Bayer et al. [2] showed that such call sequences enable accurate family clustering. It offers behavioral fidelity and resistance to packing (packed code is necessarily unpacked at run time), but at a cost orders of magnitude higher (minutes per sample) and with only partial coverage of activated code paths. Its chief obstacle is the anti-analysis arsenal of modern malware [16]: virtual-machine and debugger detection, time bombs that outlast a sandbox session, and conditional activation gated on a date, locale, or specific installed application. The complementary limitations of the two paradigms—static fragility under packing versus dynamic cost and partial coverage—motivate hybrid analysis [16].

The MABEL dataset [17] occupies an intermediate position: although it contains no genuine execution traces, it includes declarative capability-extraction results (YARA, CAPA [18], MITRE ATT&CK [12]) that encode operational semantics through purely static means. This duality is central to the present work: the same CAPA/YARA columns are a source of label leakage when used as predictors for family classification, yet legitimate target labels when the task is reframed as capability detection.

### *B. Datasets and Benchmarks*

EMBER [4], introduced by Anderson and Roth, extracts LIEF-based static features from 1.1 million PE binaries and became a de-facto standard, but it is fundamentally a binary-detection benchmark (malicious vs. benign) whose label granularity is insufficient for multi-class family classification, and it lacks behavioral capability indicators. SOREL-20M [5] scales the same philosophy to roughly 20 million samples with EMBER-compatible LIEF features and timestamps; its scale is unmatched, yet its purpose remains large-scale binary detection, its labels inherit antivirus-consensus noise [6], and its feature coverage is narrower than MABEL’s multi-modal pipeline. The Android-specific Drebin and MalGenome corpora [19] are out of scope for Windows PE.

MOTIF [6] takes the opposite stance, prioritizing label quality over scale: 3,095 samples across 454 families with ground-truth labels verified against malware source code and expert analysis—the largest expert-labeled public corpus at publication. Its scale makes it unsuitable as a standalone training set, but its demonstration that much reported performance reflects overfitting to noisy labels directly shaped the leakage-aware design of this work. BODMAS [11] supplies timestamped, family-labeled PE features and motivates the temporal study in Section V. MABEL [17], [20], produced by Action AI Institute with family attribution sourced from vx-underground [3], provides over 82,000 samples across 400+ families with multi-modal static features, offering both the breadth and the temporal metadata required for the drift analysis pursued here.

### *C. Model Aging and Temporal Robustness*

Transcend [10] (USENIX Security 2017) introduced conformal evaluation to detect classifier aging before observable accuracy collapse. TESSERACT [7] (USENIX Security 2019) constrains experimental design to spatially and temporally consistent configurations, demonstrating that previously reported accuracy is substantially overestimated once spatial and temporal bias are corrected. FARM [21] addresses drift via few-shot adaptation. The temporal protocol in Section V follows the TESSERACT prescription strictly. Despite this body of work, a systematic, lifecycle-aware treatment that combines a rigorous pipeline, a temporal study, and a leakage-aware capability reformulation on a single contemporary PE corpus remains scarce; this paper provides one.

## III. Dataset, Pipeline, and Methodology

### *A. The `MABEL_CONDENSED` Dataset*

MABEL (Malware Analysis Benchmark for Artificial Intelligence and Machine Learning), version 2.10, is produced by Action AI Institute and distributed through a public GitHub repository [17]. Binary samples and family attributions originate from vx-underground [3]; the reference publication is the ESORICS SECAI 2025 paper of Sonya et al. [20]. The corpus comprises over 82,000 samples spanning 400+ families, characterized by large-scale automated binary analysis. MABEL ships in two configurations: the full configuration and the condensed configuration (≈300 selected features). This work uses the condensed configuration exclusively; the reduction is dimensional (applied to the feature space, not the sample set), so both configurations describe the same entities. `MABEL_CONDENSED` was designed for rapid experimentation, model interpretability, and feature-importance analysis—goals aligned with this study.

After preprocessing (Section III-B), the final feature matrix contains 213 attributes (76 numeric and 137 categorical) organized into structural categories: file/section sizes, PE-header fields, instruction counts derived from disassembly, security attributes such as Data Execution Prevention/No-Execute (DEP/NX), Position-Independent Code (PIC), and stack canary, as well as compiler/linker metadata. The latter—detected compiler families, linker versions, and PE version-resource strings—carry implicit signals about the author and toolchain and have been exploited in malware-attribution and family-grouping research, notably via the PE32 Rich header [22]. Behavioral capability columns (YARA, CAPA, MITRE ATT&CK, MBC) are removed because, depending on the task, they act either as label-leakage sources (family classification) or as target labels (capability detection).

MABEL’s features are themselves the product of an eight-stage automated extraction pipeline applied to each binary: static PE-header and section-table inspection; disassembly and instruction counting; security-attribute extraction; signature and capability scanning with ClamAV, YARA, and Mandiant CAPA [18] cross-referenced to MITRE ATT&CK [12] and the Malware Behavior Catalog (MBC) [23]; and compiler/linker attribution with fuzzy hashing (ssdeep) and import hashing (imphash). The capability-scanning stage alone yields boolean indicators across more than seventy behavioral dimensions, which become the prediction targets of Section VI rather than features.

### *B. Anti-Leakage Preprocessing Pipeline*

Preprocessing is designed not merely to make data consumable by learners but to enforce a protocol that excludes leakage between the train and test partitions—a recognized cause of performance overestimation [7-8]. The pipeline distinguishes operations that require no learning from data (pre-split cleaning, removal of identifier columns, rare-family grouping) from operations that estimate parameters (median imputation, scaling, encoding); the latter are fitted exclusively on the training partition and only then applied to the test partition.

Concretely: unique identifiers and high-cardinality columns are removed; columns with excessive missing values are dropped; all 32 columns derived from post-execution behavioral analysis (categorized YARA, CAPA, MITRE ATT&CK, MBC, ClamAV) are removed to prevent label leakage; and families with fewer than 50 samples are grouped into a collective *Other* class so that per-class metrics remain statistically stable [24]. Numeric features are median-imputed and standardized with `StandardScaler` (fitted on the training set only); categorical features are ordinally encoded; the two streams are merged via a `ColumnTransformer`. Class imbalance (ratios of 50–100× after grouping) is mitigated primarily through inverse class weighting (`class_weight='balanced'`); SMOTE, tested as a comparison point, produced only marginal macro-F1 gains at higher training cost and synthetic-noise overfitting risk [25], and was therefore not used in the final pipeline.

Two further classes of columns are discarded for reasons of generalization rather than leakage. Eighteen identifier-type columns—cryptographic hashes (MD5, SHA-1, SHA-224/256/384/512), file and sample names, and free-text metadata such as internal name, company, and product—have cardinality nearly equal to the number of samples; any model using them would memorize training identities instead of learning generalizable patterns [26]. Fuzzy and import hashes (ssdeep, imphash), although valuable for forensic similarity [15], are effectively unique per sample and do not generalize to families. The 50-sample threshold for the *Other* group is itself principled: under an 80/20 split a family with fewer than 50 samples would have under ten test samples, making its per-class precision, recall, and F1 statistically unstable [24].

Categorical handling is deliberately leakage-safe and deployment-robust. A stateless normalization step maps every cell to either a missing marker or a string; missing values are then imputed with a dedicated constant token rather than the mode, because the presence or absence of a field is itself informative in malware analysis—a binary that exposes no version resource differs semantically from one that exposes a specific version. Strings are then ordinally encoded with `handle_unknown` configured so that any category seen at test time but absent from training maps to a reserved value ($-1$) instead of raising an error, which is essential as new categories appear naturally with corpus evolution. Ordinal encoding was preferred over one-hot encoding because the large number of categorical columns and the moderate cardinality of several of them would cause a dimensionality explosion under one-hot, harming both training time and the generalization of linear models [27].

### C. Implementation and Reproducibility

The pipeline is built on the Python scientific stack—pandas [28], NumPy [29], scikit-learn [30], and imbalanced-learn [31]. The condensed corpus is distributed as size-limited CSV segments and reconstructed once into a single DataFrame; an auxiliary metadata file specifying the correct per-column `dtype` is applied with explicit casting to prevent the silent `int→float` promotion that pandas performs when a column mixes integers and missing values. The string family label is integer-encoded with `LabelEncoder`, and the feature matrix is split into numeric and categorical streams by inferred type.

Leakage discipline is enforced structurally rather than by convention: the train/test split (80/20, stratified on the label) is performed immediately after stateless cleaning, and every parameter-estimating transform is wrapped in a scikit-learn `Pipeline` combined with a `ColumnTransformer`. When `fit()` is called on the training partition, all statistics (medians, scaling parameters, encoding maps) are learned only from training data; when `transform()` is applied to the test partition, those same fixed parameters are reused. This guarantees—by construction, independent of pipeline complexity—that no preprocessing statistic crosses the train/test boundary, which is the most common silent source of inflated results [8], [23].

Thirteen classifiers representing five algorithmic paradigms were evaluated: tree-based ensembles (Random Forest, Extra Trees [32]); gradient-boosting ensembles (XGBoost [33], LightGBM [34], CatBoost [35], and the classic scikit-learn Gradient Boosting [26]); linear models (Logistic Regression, Ridge Classifier, SGD Classifier, Linear SVM); instance-based and probabilistic models ($k$-Nearest Neighbors, Gaussian Naive Bayes); and a neural network (Multi-Layer Perceptron). This breadth supports a fair comparison of how different inductive biases behave on high-dimensional, imbalanced static-PE data.

The choice of a broad model family rather than a single reference algorithm follows the no-free-lunch observation that performance depends strongly on data shape, dimensionality, and class imbalance [27]. MABEL is demanding on all three axes: it mixes continuous numeric features (entropy, section sizes, counters) with variable-cardinality categorical features, and after grouping rare families into *Other* the imbalance ratio between the most and least frequent class still exceeds 180:1. Tree-based ensembles are expected to excel here because they capture non-linear feature interactions—the joint signal of section entropy and the presence of specific PE imports is far more informative than either feature alone—without manual feature engineering [28-29]. Among them, LightGBM [34] combines Gradient-based One-Side Sampling, Exclusive Feature Bundling, and leaf-wise tree growth, making it one of the fastest boosting implementations at MABEL scale, while XGBoost [33] adds explicit L1/L2 regularization and a sparsity-aware split finder that handles encoded-missing values natively.

### D. Hyperparameter Optimization and Evaluation

Hyperparameters were tuned with Optuna [36] using the Tree-structured Parzen Estimator, with log-uniform sampling for learning rates and regularization coefficients [37]. For gradient-boosting models the search space included the number of iterations, learning rate, maximum depth, row/column subsampling, and L1/L2 regularization; tree ensembles searched over the number of trees, depth, split criteria, and features per split; linear models searched the regularization coefficient; and the MLP searched architecture, regularization, learning rate, and batch size. Models were assessed with 5-fold stratified cross-validation on the training set—reported as mean ± standard deviation to reduce the variance of a single random split [14]—then evaluated once on a held-out test set never touched during tuning or feature selection, in line with leakage-avoidance recommendations [7-8]. When SMOTE was used as a comparison point it was fitted on the training fold only (with `k_neighbors` adapted to the smallest class) and never on test data, since injecting synthetic samples into evaluation would itself constitute leakage [8]. Reported metrics are accuracy, weighted F1 (aligned with accuracy under imbalance), macro F1 (treating all classes equally, so the macro–weighted gap indicates minority-class behavior), and weighted one-vs-rest ROC-AUC (robust to decision thresholds; reported N/A for the three models without calibrated probabilities).

## IV. Malware Family Classification

All thirteen models were tuned with Optuna, cross-validated on the training set, and evaluated once on the held-out test set. Table I summarizes test performance (values rounded to four decimals), sorted by test accuracy.

The results stratify into three clear tiers. The first tier—XGBoost, LightGBM, Extra Trees, Random Forest, CatBoost—attains test accuracy between 93.2% and 95.0% with ROC-AUC above 0.997. The second tier (classic Gradient Boosting, Linear SVM, Ridge, $k$-NN, Logistic Regression, MLP) spans 69.5–90.7% accuracy: usable, but clearly below the first tier. The third tier (Gaussian NB, SGD) falls below 60% and is not competitive here.

TABLE I. COMPARATIVE PERFORMANCE OF THE THIRTEEN CLASSIFIERS ON `MABEL_CONDENSED`

| Model | CV F1-Wtd | Test Acc | Test F1-Mac | Test F1-Wtd | Test Prec | Test Recall | Test ROC-AUC |
| --- | --- | --- | --- | --- | --- | --- | --- |
| XGBoost | 0.9623 | 0.9504 | 0.8740 | 0.9502 | 0.9572 | 0.9504 | 0.9990 |
| LightGBM | 0.9618 | 0.9454 | 0.8761 | 0.9442 | 0.9566 | 0.9454 | 0.9989 |
| Extra Trees | 0.9357 | 0.9334 | 0.8300 | 0.9354 | 0.9445 | 0.9334 | 0.9977 |
| Random Forest | 0.9339 | 0.9319 | 0.8416 | 0.9333 | 0.9398 | 0.9319 | 0.9973 |
| CatBoost | 0.9414 | 0.9325 | 0.8431 | 0.9319 | 0.9385 | 0.9325 | 0.9978 |
| Gradient Boosting | 0.9485 | 0.9066 | 0.8222 | 0.9085 | 0.9300 | 0.9066 | 0.9953 |
| Linear SVM | 0.8569 | 0.7476 | 0.5599 | 0.7683 | 0.8337 | 0.7476 | N/A |
| Ridge Classifier | 0.7551 | 0.7359 | 0.5429 | 0.7367 | 0.7962 | 0.7359 | N/A |
| *k*-Nearest Neighbors | 0.9117 | 0.7204 | 0.4553 | 0.7287 | 0.7690 | 0.7204 | 0.8822 |
| Logistic Regression | 0.8216 | 0.6948 | 0.4669 | 0.7182 | 0.8094 | 0.6948 | 0.9343 |
| MLP Neural Net | 0.8756 | 0.7090 | 0.4158 | 0.7156 | 0.7436 | 0.7090 | 0.9171 |
| Gaussian NB | 0.6658 | 0.5958 | 0.4497 | 0.6276 | 0.8008 | 0.5958 | 0.9465 |
| SGD Classifier | 0.7211 | 0.5211 | 0.3283 | 0.5921 | 0.7763 | 0.5211 | N/A |

A key diagnostic is the CV–test gap. For the first tier it is under one percentage point for XGBoost and LightGBM, indicating strong generalization. The *k*-NN classifier shows the largest gap—19.4 points between CV F1-Wtd (0.9117) and test F1-Wtd (0.7287)—a characteristic sign of overfitting on dataset-specific structure: random splits preserve campaign/sub-variant sub-structure that an independent test set does not reproduce, a documented case of spatial bias [7]. The macro–weighted F1 gap ($\approx 7$–10 points for tree ensembles versus $> 25$ points for the MLP and Logistic Regression) confirms that tree ensembles generalize to rare families while linear models and the MLP sacrifice minority classes [38].

### *A. Feature-Importance Interpretation (SHAP)*

Global feature importance was computed with SHAP [39] (`TreeExplainer` for tree ensembles, `LinearExplainer` for linear models), CatBoost’s native `PredictionValuesChange`, and permutation importance for *k*-NN, MLP, and Gaussian NB. For XGBoost, `binary_file_size` dominates (mean $|\text{SHAP}| \approx 0.32$, about $2.5\times$ the next feature), followed by `trid` (a type identifier from known binary patterns), `linker_version`, and `compiler_details`, with `count_INT3` (the `0xCC` software-breakpoint instruction used in anti-debugging) among the top ten. LightGBM confirms this ranking with a slightly more even distribution, explaining its marginally higher macro-F1. Random Forest and Extra Trees diverge: Random Forest leads with `major_linker_version` (SHAP magnitudes two orders smaller, reflecting averaging across many trees and yielding excellent stability), while Extra Trees concentrates importance on boolean security attributes (DEP/NX, PIC, local symbols)—an intrinsic effect of aggressive split randomization that favors binary features.

Linear models reveal a semantically problematic concentration: Linear SVM and Logistic Regression are dominated by address-type features (`execution_start_address`, `address_of_entry`), which encode compilation/loading conventions rather than malicious semantics, capping near-linear separability at ~75% accuracy; Ridge instead leans on instruction counts (`count_RET`) and `bitness`. Across the top models, importance converges on a common structural subset—`binary_file_size`, `trid`, `linker`, `linker_version`, `compiler_details`, `count_INT3`, `address_of_entrypoint`, `dll_characteristics`—all obtainable through static analysis alone. This empirically confirms that well-chosen static features support state-of-the-art family classification within the limits of TESSERACT-style evaluation [7], and validates removing YARA/CAPA/ATT&CK features, which had previously dominated SHAP rankings in a label-leakage pattern.

The macro–weighted F1 gap deserves closer reading because it localizes where errors concentrate. For the first-tier ensembles the gap is roughly 7–10 points (XGBoost: 0.9502 weighted vs. 0.8740 macro), meaning the residual error is dominated by a minority of low-support classes rather than spread uniformly; the dominant families are classified almost perfectly. Two structural confusion patterns recur. First, semantically adjacent families built on shared toolchains or shared packers collide because their PE-structural fingerprints—linker version, entry-point layout, section sizes—are nearly identical, an inherent ceiling of static features that no amount of tuning removes. Second, the collective *Other* class, which aggregates every family below the 50-sample threshold, is intrinsically heterogeneous and is therefore the single largest contributor to macro-F1 loss; it behaves less like a family than like a residual bucket. This is precisely the class that becomes operationally dominant under temporal evaluation (Section V) and that motivates the capability reformulation (Section VI).

## V. MODEL AGING AND CONCEPT DRIFT

Section IV answers “how well do models generalize to new samples from the same distribution?” This section answers the operationally more relevant question: “how well do they generalize to samples that appear after training?” Following TESSERACT strictly [10], [7], the whole corpus with year $\leq 2020$ forms a single training window (17,383 samples) and the years 2021, 2022, and 2023 form three independent test windows. Models are trained once and evaluated successively without retraining and without re-optimizing hyperparameters; rare-family grouping is fixed from the training window only, so any family absent from training (new or grouped) maps to *Other*. Per-sample timestamps are taken from the PE `file_modification_date_time` field (the only uniformly available source), acknowledging the timestomping caveat. Of 82,171 samples, only 6 timestamps failed to parse.

The timestamp source warrants a caveat. The PE compilation timestamp can be deliberately falsified (timestomping) and is occasionally absent or implausible, so individual dates are noisy. Two factors nonetheless make the aggregate analysis sound: the partitioning operates at year granularity, which absorbs small per-sample errors, and the temporal distribution is heavily concentrated in 2022 (66.4% of the corpus), a window large enough that its statistics are robust to a minority of corrupted timestamps. The principal limitation is the opposite tail—the 2023 window holds only 1,278 samples (1.6%)—so conclusions drawn there are read as directional and cross-checked against the statistically ample 2022 window, which exhibits the same trends.

Table II reports accuracy and weighted F1 per test year, with the cumulative drift

$$\Delta = \text{F1-Wtd}(2023) - \text{F1-Wtd}(2021),$$

sorted by F1-Wtd(2021).

TABLE II. MODEL PERFORMANCE OVER SUCCESSIVE TEMPORAL WINDOWS (TRAINING ≤ 2020)

| Model | Acc 2021 | Acc 2022 | Acc 2023 | F1-Wtd 2021 | F1-Wtd 2022 | F1-Wtd 2023 | Δ Drift |
|---|---|---|---|---|---|---|---|
| XGBoost | 0.7669 | 0.6319 | 0.6416 | 0.7830 | 0.7215 | 0.7714 | −0.0116 |
| LightGBM | 0.7612 | 0.7001 | 0.6135 | 0.7762 | 0.7666 | 0.7511 | −0.0251 |
| Extra Trees | 0.7077 | 0.5089 | 0.3114 | 0.7364 | 0.6306 | 0.4707 | −0.2657 |
| Gradient Boosting | 0.7120 | 0.6061 | 0.4742 | 0.7330 | 0.7052 | 0.6346 | −0.0984 |
| Random Forest | 0.6999 | 0.6032 | 0.4374 | 0.7250 | 0.7248 | 0.6028 | −0.1222 |
| CatBoost | 0.7146 | 0.6371 | 0.6315 | 0.7244 | 0.7264 | 0.7629 | +0.0385 |
| Ridge Classifier | 0.5222 | 0.1965 | 0.0133 | 0.5527 | 0.1937 | 0.0219 | −0.5308 |
| Gaussian NB | 0.4984 | 0.1458 | 0.0493 | 0.5461 | 0.1614 | 0.0907 | −0.4554 |
| Linear SVM | 0.5013 | 0.2037 | 0.0516 | 0.5321 | 0.2191 | 0.0966 | −0.4355 |
| Logistic Regression | 0.3865 | 0.1748 | 0.0438 | 0.4186 | 0.2293 | 0.0825 | −0.3361 |
| *k*-Nearest Neighbors | 0.2563 | 0.1748 | 0.1095 | 0.3182 | 0.2618 | 0.1913 | −0.1269 |
| SGD Classifier | 0.1940 | 0.1331 | 0.0149 | 0.2455 | 0.1831 | 0.0292 | −0.2163 |
| MLP Neural Net | 0.2134 | 0.2014 | 0.1377 | 0.2427 | 0.2718 | 0.2392 | −0.0035 |

The comparison with Section IV illustrates TESSERACT’s systematic bias empirically. Under a random split XGBoost reaches F1-Wtd = 0.9502; with a single year of temporal advance (2021) it drops to 0.7830, and on 2023 to 0.7714—a loss of roughly 17–18 points. This is not an intrinsic weakness of XGBoost but the performance inflation introduced by random splits, which place related variants in both train and test. Across models the F1 degradation ranges from ~18 points for the most robust tree ensembles to over 70 points for linear models (Ridge falls from 0.7367 to 0.0219 on 2023), bracketing the ~50% reduction reported by TESSERACT [7] and confirming the effect extends from Android binary detection to multi-class PE family classification.

Temporal-robustness ranking differs from static-performance ranking. XGBoost remains first (smallest $\Delta = -0.0116$), closely followed by LightGBM (−0.0251). CatBoost shows an apparent paradox—F1-Wtd rises while accuracy falls—explained by the 2023 composition (87.1% unseen families mapped to *Other*, a class CatBoost predicts frequently). Linear and distance-based models degrade catastrophically (Ridge −53, Gaussian NB −46, Linear SVM −44 points), converging to near-random performance because rigid linear boundaries cannot accommodate marginal density shifts. The MLP’s tiny $\Delta$ (−0.0035) is an artifact of already-poor 2021 performance (0.2427), not robustness; $\Delta$ is informative only for models that start usable.

Notably, no model approaches the Section IV performance (0.9504 for XGBoost) under temporal partitioning—a direct caution that any malware-classification result above 90% should be read skeptically absent strict temporal evaluation.

## *A. Emergence of New Families*

A plausible cause of degradation is the continuous appearance of families absent from training. Table III quantifies it: the fraction of samples from unseen families grows exponentially—12.7% in 2021, 47.3% in 2022, 87.1% in 2023—reflecting both commodity malware-as-a-service proliferation and continued innovation (Amadey, AsyncRAT, AgentTesla, AXLocker, and others).

TABLE III. EMERGENCE OF NEW MALWARE FAMILIES IN THE TEST WINDOWS

| Year | Total | New fam. | New-family samples (%) |
|---|---|---|---|
| 2021 | 8,911 | 79 | 1,134 (12.7%) |
| 2022 | 54,593 | 168 | 25,804 (47.3%) |
| 2023 | 1,278 | 171 | 1,113 (87.1%) |

For a model trained on ≤ 2020, the only correct prediction for an unseen-family sample is *Other*. Models that allocate decision capacity to *Other*—by design (CatBoost ordered boosting) or by posterior averaging (Random Forest)—gain a relative advantage on windows rich in new families, whereas linear models and *k*-NN tend to misassign new samples to known families. The operational implication is that open-set recognition is not an optional add-on but an essential component of any deployed classifier.

## *B. Feature Drift*

To localize drift, a normalized drift score was computed for each numeric feature as:

$$\text{drift}(f, \text{year}) = \frac{\left|\mu_{\text{test}}(f, \text{year}) - \mu_{\text{train}}(f)\right|}{\sigma_{\text{train}}(f) + \varepsilon},$$

measuring, in training standard deviations, how far a feature’s mean has shifted; values near 0 indicate stability, values above 1 indicate substantial drift [7]. Table IV lists the five most unstable features.

These features have coherent interpretations: `is_canary_enabled` reflects changing toolchain defaults (newer MSVC/MinGW enable stack protection by default); the debugging-metadata flags reflect evolving stripping conventions. Most importantly, `count_INT3` is simultaneously one of the most informative features for XGBoost (Section IV-A) and one of the most drifting—a negative synergy between importance and instability that directly explains degradation: as the feature’s distribution shifts, the decision boundaries that rely on it become progressively less precise. `count_MOV` reflects structural drift tied to compiler evolution, which no feature selection can eliminate.

TABLE IV. TOP FIVE FEATURES BY MAXIMUM DRIFT OVER 2021–2023

| Feature | Semantic category |
| --- | --- |
| `is_canary_enabled` | Security attribute (stack protection) |
| `count_INT3` | Instruction count (`0xCC` breakpoint) |
| `is_local_symbols_present_lsyms` | Debugging metadata |
| `is_line_numbers_present_in_binary` | Debugging metadata |
| `count_MOV` | Data-transfer instruction count |

### *C. Operational Interpretation*

The observed XGBoost accuracy gap—0.9504 (random) versus 0.7669 (2021) versus 0.6416 (2023)—places the loss precisely within the TESSERACT-predicted range. Section IV thus remains a valid optimistic upper bound, not an operational estimate. For XGBoost and LightGBM, weighted F1 stays above 0.75 over a 1–3 year horizon with perceptible degradation, suggesting a reasonable retraining cadence of 3–6 months; linear and distance-based models are effectively unusable without frequent retraining. Because part of the degradation stems from compiler/toolchain evolution rather than adversarial innovation, excluding the most unstable features could trade a small near-window penalty for substantially better far-window stability—a direction consistent with FARM [21] and other drift-adaptation frameworks.

## VI. MULTI-LABEL CAPABILITY DETECTION

Family classification has two limitations exposed above: it collapses on unseen families (87.1% of 2023 samples can only be labeled *Other*), and the family taxonomy is not consensual across vendors [6]. This section reframes the task from “which family?” to “what can this binary do?” Capability labels (persistence, defense evasion, discovery, collection, privilege escalation, impact, command-and-control, credential access, execution, anti-VM/anti-debug, crypto usage, ransomware indicators) are independent of family identity—hence applicable to new samples—standardized via MITRE ATT&CK [12], [40] and YARA, and naturally multi-faceted, since one sample can exhibit several capabilities simultaneously [41].

### *A. Label Construction*

The 12 binary labels were derived from two complementary MABEL sources. Nine come from the `mitre_attack_tactic` column (MITRE tactics identified by the Mandiant CAPA pipeline [18] from static analysis): Persistence, Defense Evasion, Discovery, Collection, Privilege Escalation, Impact, Command and Control, Credential Access, Execution. Three come from categorized YARA columns: `anti_vm_anti_debug`, `crypto_usage`, `ransomware_indicator`. Table V shows label prevalence over the full corpus.

TABLE V. PREVALENCE OF THE 12 CAPABILITY LABELS IN THE MABEL CORPUS

| Label | Source | Positive (prev.) |
| --- | --- | --- |
| `defense_evasion` | MITRE | 68,836 (83.8%) |
| `execution` | MITRE | 62,634 (76.2%) |
| `discovery` | MITRE | 59,559 (72.5%) |
| `crypto_usage` | YARA | 57,739 (70.3%) |
| `anti_vm_anti_debug` | YARA | 50,328 (61.2%) |
| `collection` | MITRE | 24,159 (29.4%) |
| `privilege_escalation` | MITRE | 17,721 (21.6%) |
| `impact` | MITRE | 15,965 (19.4%) |
| `persistence` | MITRE | 13,370 (16.3%) |
| `command_and_control` | MITRE | 6,678 (8.1%) |
| `credential_access` | MITRE | 2,651 (3.2%) |
| `ransomware_indicator` | YARA | 870 (1.1%) |

The mean number of positive labels per sample is 4.63; the distribution is strongly imbalanced (dominant labels above 70%, rare labels below 5%). The labels are also strongly co-occurrent rather than independent: defense evasion, execution, and discovery appear together in the large majority of samples, and credential access rarely occurs without command-and-control. This structure has two consequences. It explains why the task is tractable from static features—capabilities cluster into a few recurrent behavioral profiles that leave consistent structural footprints—and it means the simple One-vs-Rest decomposition, which treats each label independently, already captures most of the signal, while leaving a documented avenue (classifier chains or label-powerset variants that model label correlations explicitly) for future refinement.

### *B. Eliminating Indirect Label Leakage*

The feature space mirrors Section III. Because 12 of the removed columns are the direct source of the target labels, keeping any of them would reduce the task to copying a source column onto its target [8]. An additional, subtler issue arose: the Malware Behavior Catalog (MBC) columns, although taxonomically distinct from MITRE ATT&CK, are produced by the same CAPA pipeline and are correlated by construction; SHAP analysis on preliminary models showed them dominating predictions for all 12 labels—a clear indirect-leakage signal. They were therefore removed as well. In total 32 leakage-source columns were removed, leaving exactly 213 features as in Section IV. The lesson is general: for tasks derived from automated pipelines, removing direct source columns is insufficient; any column produced by the same pipeline must be treated as a potential indirect leakage source and validated empirically with importance analysis.

### *C. Protocol and Results*

Four models were trained with the One-vs-Rest (OvR) strategy: LightGBM, XGBoost, Random Forest, and MLP, each predicting the 12 labels through independent binary classifiers. The train/test split (80/20, stratified on the dominant label) yields 65,736 training and 16,435 test samples. Five complementary metrics are reported: Hamming loss (fraction of wrong (sample, label) pairs), micro-F1 (frequent-label dominated), macro-F1 (equal per-label weight), sample-averaged F1, and subset accuracy (all 12 labels correct simultaneously—the strictest). Table VI summarizes the results.

TABLE VI. MULTI-LABEL MODEL PERFORMANCE ON THE TEST SET

| Model | Hamming Loss | Micro F1 | Macro F1 | Sample-avg F1 | Subset Acc. | Train time (s) |
|---|---|---|---|---|---|---|
| XGBoost (OvR) | 0.0106 | 0.9862 | 0.9799 | 0.9451 | 0.9140 | 41.1 |
| LightGBM (OvR) | 0.0109 | 0.9858 | 0.9820 | 0.9416 | 0.9109 | 34.2 |
| Random Forest (OvR) | 0.0110 | 0.9856 | 0.9786 | 0.9444 | 0.9127 | 82.2 |
| MLP Neural Net (OvR) | 0.0717 | 0.9028 | 0.8740 | 0.8331 | 0.6238 | 998.0 |

XGBoost (OvR) achieves the best overall result—Hamming loss 0.0106 (only 1.06% of (sample, label) pairs wrong) and subset accuracy 0.9140, meaning 91.4% of samples have all 12 labels predicted correctly at once. The top three models differ by under 0.5 points on subset accuracy; LightGBM is preferable operationally (shortest training time and best macro-F1, indicating slightly better rare-label coverage). The MLP remains sub-optimal (below 90% micro-F1, below 63% subset accuracy) at an order-of-magnitude higher cost, consistent with Section IV.

Per-label performance (Table VII) is strikingly uniform, even on rare labels: `ransomware_indicator` (only 174 positive test samples) still reaches F1 = 0.946. This indicates that structural PE signals (imports, sections, instruction counts) are sufficiently discriminative to predict capabilities precisely without dynamic inspection, and that even low-prevalence capabilities exhibit strong, consistent structural patterns (e.g., WinCrypt imports and large initialized-data sections for crypto/ransomware).

TABLE VII. PER-LABEL PERFORMANCE OF XGBOOST (OVR)

| Label | F1 | Prec. | Rec. | Sup. |
|---|---|---|---|---|
| `discovery` | 0.994 | 0.993 | 0.994 | 11,982 |
| `execution` | 0.994 | 0.993 | 0.994 | 12,575 |
| `anti_vm_anti_debug` | 0.988 | 0.990 | 0.987 | 9,935 |
| `defense_evasion` | 0.986 | 0.981 | 0.990 | 13,766 |
| `credential_access` | 0.986 | 0.998 | 0.975 | 554 |
| `command_and_control` | 0.985 | 0.999 | 0.971 | 1,308 |
| `collection` | 0.985 | 0.996 | 0.974 | 4,801 |
| `crypto_usage` | 0.981 | 0.980 | 0.982 | 11,537 |
| `impact` | 0.981 | 0.998 | 0.965 | 3,111 |
| `privilege_escalation` | 0.979 | 0.999 | 0.959 | 3,471 |
| `persistence` | 0.954 | 0.998 | 0.914 | 2,689 |
| `ransomware_indicator` | 0.946 | 0.981 | 0.914 | 174 |

### *D. Generalization to Rare/Unseen Families*

The central claim—capability detection generalizes to samples from unseen families while family classification fails—was tested directly. Rare families (fewer than 50 samples) were grouped into *Other* in Section IV, so no rare-family name exists as a valid output label; the only correct prediction is *Other*. On 634 rare-family samples from the test set, Table VIII shows a dramatic stratification: gradient-boosted trees predict *Other* (“honestly” acknowledging taxonomy limits) for ~88% of samples, whereas linear models predict *Other* in under 2% of cases—i.e., in over 98% of cases they confidently assign a wrong known family, which is actively misleading for SOC triage.

On the same 634 samples, the XGBoost (OvR) capability classifier retains near-identical performance (Table IX): degradation is below 1.1 points on micro/macro-F1 and below 4 points on subset accuracy, with per-label F1 remaining high (0.996 `execution`, 0.991 `discovery`, 0.945 `privilege_escalation`). This empirically validates the theoretical argument: capabilities are independent of family identity and predictable with high accuracy even on unseen families, so a capability-based triage system remains useful for novel malware where a family-only system would answer “unknown” or assign a wrong label.

TABLE VIII. FAMILY-CLASSIFIER BEHAVIOR ON 634 RARE-FAMILY SAMPLES (ONLY CORRECT LABEL: OTHER)

| Family model | Other (ok) | Wrong fam. | % Other |
|---|---|---|---|
| XGBoost | 564 | 70 | 88.96 |
| LightGBM | 557 | 77 | 87.85 |
| CatBoost | 502 | 132 | 79.18 |
| Gradient Boosting | 478 | 156 | 75.39 |
| Random Forest | 349 | 285 | 55.05 |
| Extra Trees | 315 | 319 | 49.68 |
| *k*-Nearest Neighbors | 219 | 415 | 34.54 |
| MLP Neural Net | 191 | 443 | 30.13 |
| SGD Classifier | 64 | 570 | 10.09 |
| Logistic Regression | 9 | 625 | 1.42 |
| Linear SVM | 9 | 625 | 1.42 |
| Gaussian NB | 8 | 626 | 1.26 |
| Ridge Classifier | 0 | 634 | 0.00 |

TABLE IX. CAPABILITY CLASSIFIER: RARE FAMILIES VS. GENERAL TEST SET

| Metric | General | Rare fam. | Diff. |
|---|---|---|---|
| Hamming Loss | 0.0106 | 0.0147 | +0.0041 |
| Micro F1 | 0.9862 | 0.9756 | −0.0106 |
| Macro F1 | 0.9799 | 0.9685 | −0.0114 |
| Sample-avg F1 | 0.9451 | 0.8661 | −0.0790 |
| Subset Accuracy | 0.9140 | 0.8801 | −0.0339 |

Family classification and capability detection are therefore complementary rather than redundant. For known families, family classification provides a direct attribution useful for knowledge-base lookups; for unknown families—which Section V shows become dominant at long temporal horizons—capability detection provides a direct behavioral characterization usable for incident triage. A mature operational system should combine both into a unified prediction of the form “family X (low confidence); capabilities: persistence, defense evasion, credential access.”

## VII. CONCLUSION

We built and evaluated a reproducible, leakage-free pipeline for malware family classification on `MABEL_CONDENSED` across three core objectives. Comparing thirteen classifiers from five algorithmic families, we found that XGBoost performs best (0.9504 test accuracy, 0.9990 weighted ROC-AUC). SHAP interpretation confirmed that top models rely on structural PE features rather than auxiliary behavioral signatures, validating our exclusion of CAPA, MITRE, and YARA columns.

Under a strict TESSERACT temporal split, we showed that random partitioning systematically inflates performance: XGBoost loses ~18 weighted F1 points relative to random splits, while linear classifiers drop by over 70 points. We identified the surge in unseen families (12.7% → 87.1% over three years) as the primary driver of concept drift, shifting the model ranking and leaving XGBoost and LightGBM as the only operationally viable options.

Finally, we overcame the limits of family classification on novel malware by reformulating the task into predicting 12 MITRE/YARA behavioral capabilities simultaneously. XGBoost (OvR) reached 0.0106 Hamming loss and 0.9140 subset accuracy with consistent performance across labels. Most notably, on rare-family samples where family classifiers default to the uninformative *Other* class (~88% of the time for top models), our capability classifier preserves nearly full performance (0.8801 vs. 0.9140 subset accuracy), providing strong empirical backing for the multi-label paradigm.

## *A. Main Contributions and Limitations*

The principal contributions are: (i) a preprocessing/training pipeline that enforces train–test separation by construction and is fully reproducible; (ii) identification and removal of a subtle indirect label-leakage source (the MBC columns), validated through SHAP; (iii) empirical reproduction of TESSERACT’s temporal-bias phenomenon for multi-class PE family classification, yielding a concrete estimate of operational model lifetime; and (iv) a comparative demonstration that capability detection generalizes to unseen families where family classification does not. Three limitations should be acknowledged: all features are static (no dynamic traces), so models are vulnerable to advanced packing/obfuscation; labels originate from automated pipelines (vx-underground, CAPA, YARA) rather than expert ground truth [6]; and the 2023 window is small (1,278 samples), so small differences there should be read cautiously, although the trends agree with the statistically ample 2022 window.

## *B. Future Work*

Future directions include: a reproducible PE feature extractor (e.g., using LIEF [42] and Capstone) to validate conclusions on out-of-MABEL samples (MalwareBazaar, VirusShare, the expert-verified MOTIF corpus [6]) and to enable operational integration; explicit open-set recognition [43] to flag unknown families and reject benign software; continuous drift adaptation via few-shot methods such as FARM [21], active learning, and statistical drift detectors (Population Stability Index, Kolmogorov–Smirnov) that trigger retraining only when needed; and extension of the leakage-aware, temporally rigorous methodology beyond PE to ELF, Mach-O, and DEX formats.

More broadly, the results argue for a shift in how malware-classification systems are evaluated and deployed. The headline accuracy of a model on a random split is not a measure of operational value; the quantities that matter are how quickly the model ages, how it behaves on samples it has never seen, and whether its output remains actionable when family attribution is impossible. Under these criteria a single number is misleading: a deployed system should report a calibrated family prediction together with an explicit unknown verdict and a set of behavioral capabilities, refresh its model on a measured cadence, and treat every feature produced by an automated pipeline as a potential leakage source until proven otherwise. The pipeline, the temporal protocol, and the capability reformulation presented here are intended as concrete, reproducible building blocks toward classifiers that remain trustworthy under the conditions in which they are actually used.

# REFERENCES

[1] X. Ugarte-Pedrero, D. Balzarotti, I. Santos, and P. G. Bringas, “SoK: Deep packer inspection: A longitudinal study of the complexity of run-time packers,” in *2015 IEEE Symposium on Security and Privacy*, San Jose, CA, 2015, pp. 659–673. doi:10.1109/SP.2015.46

[2] U. Bayer, P. M. Comparetti, C. Hlauschek, C. Kruegel, and E. Kirda, “Scalable, behavior-based malware clustering,” in *Proceedings of the 16th Annual Network and Distributed System Security Symposium (NDSS)*, San Diego, CA, 2009.

[3] vx-underground, “VX Underground: File Repository,” *vx-underground*. [Online]. Available: https://vx-underground.org/

[4] H. S. Anderson and P. Roth, “EMBER: An open dataset for training static PE malware machine learning models,” *arXiv [cs.CR]*, 2018. doi:10.48550/arXiv.1804.04637

[5] R. Harang and E. M. Rudd, “SOREL-20M: A large scale benchmark dataset for malicious PE detection,” *arXiv [cs.CR]*, 2020. doi:10.48550/arXiv.2012.07634

[6] R. J. Joyce, D. Amlani, C. Nicholas, and E. Raff, “MOTIF: A malware reference dataset with ground truth family labels,” *Comput. Secur.*, vol. 124, p. 102921, Jan. 2023. doi:10.1016/j.cose.2022.102921

[7] F. Pendlebury, F. Pierazzi, R. Jordaney, J. Kinder, and L. Cavallaro, “TESSERACT: Eliminating experimental bias in malware classification across space and time,” in *Proceedings of the 28th USENIX Conference on Security Symposium*, Santa Clara, CA, 2019, pp. 729–746.

[8] S. Kaufman, S. Rosset, C. Perlich, and O. Stitelman, “Leakage in data mining: Formulation, detection, and avoidance,” *ACM Trans. Knowl. Discov. Data*, vol. 6, no. 4, pp. 1–21, Dec. 2012. doi:10.1145/2382577.2382579

[9] Y. Chen, Z. Ding, and D. Wagner, “Continuous learning for Android malware detection,” in *Proceedings of the 32nd USENIX Conference on Security Symposium*, Anaheim, CA, 2023, pp. 1127–1144.

[10] R. Jordaney *et al.*, “Transcend: Detecting concept drift in malware classification models,” in *Proceedings of the 26th USENIX Conference on Security Symposium*, Vancouver, BC, 2017, pp. 625–642.

[11] L. Yang, A. Ciptadi, I. Laziuk, A. Ahmadzadeh, and G. Wang, “BODMAS: An open dataset for learning based temporal analysis of PE malware,” in *2021 IEEE Security and Privacy Workshops (SPW)*, San Francisco, CA, 2021, pp. 78–84. doi:10.1109/SPW53761.2021.00020

[12] The MITRE Corporation, “MITRE ATT&CK®: Adversarial Tactics, Techniques, and Common Knowledge,” *MITRE*. [Online]. Available: https://attack.mitre.org/

[13] P. Szor, *The Art of Computer Virus Research and Defense*. Upper Saddle River, NJ: Addison-Wesley Professional, 2005.

[14] A. Moser, C. Kruegel, and E. Kirda, “Limits of static analysis for malware detection,” in *Proceedings of the Twenty-Third Annual Computer Security Applications Conference (ACSAC 2007)*, Miami Beach, FL, 2007, pp. 421–430. doi:10.1109/ACSAC.2007.21

[15] J. Kornblum, “Identifying almost identical files using context triggered piecewise hashing,” *Digit. Investig.*, vol. 3, pp. 91–97, Sep. 2006. doi:10.1016/j.diin.2006.06.015

[16] M. Egele, T. Scholte, E. Kirda, and C. Kruegel, “A survey on automated dynamic malware-analysis techniques and tools,” *ACM Comput. Surv.*, vol. 44, no. 2, pp. 1–42, Feb. 2012. doi:10.1145/2089125.2089126

[17] Action AI Institute, “MABEL: Malware Analysis Benchmark for Artificial Intelligence and Machine Learning,” *GitHub*. [Online]. Available: https://github.com/action-ai-institute/MABEL-dataset

[18] Mandiant, “capa: The FLARE team’s open-source tool to identify capabilities in executable files,” *GitHub*. [Online]. Available: https://github.com/mandiant/capa

[19] D. Arp, M. Spreitzenbarth, M. Hübner, H. Gascon, and K. Rieck, “Drebin: Effective and explainable detection of Android malware in your pocket,” in *Proceedings of the 21st Annual Network and Distributed System Security Symposium (NDSS)*, San Diego, CA, 2014. doi:10.14722/ndss.2014.23247

[20] S. Y. Sonya *et al.*, “One size doesn’t fit all: A dynamic heterogeneous learning ensemble for malware family classification,” in *Computer Security. ESORICS 2025 International Workshops*, Cham, Switzerland: Springer Nature, 2026, pp. 233–253. doi:10.1007/978-3-032-16092-8_13

[21] N. H. Guldemir, O. Olukoya, and J. Martínez-del-Rincón, “FARM: Few-shot adaptive malware family classification under concept drift,” *arXiv [cs.CR]*, 2026. doi:10.48550/arXiv.2601.17907

[22] G. D. Webster *et al.*, “Finding the needle: A study of the PE32 rich header and respective malware triage,” in *Detection of Intrusions and Malware, and Vulnerability Assessment*, Cham, Switzerland: Springer, 2017, pp. 119–138. doi:10.1007/978-3-319-60876-1_6

[23] The MITRE Corporation, “Malware Behavior Catalog (MBC),” *GitHub*, v3.1, 2023. [Online]. Available: https://github.com/MBCProject/mbc-markdown

[24] M. Sokolova and G. Lapalme, “A systematic analysis of performance measures for classification tasks,” *Inf. Process. Manag.*, vol. 45, no. 4, pp. 427–437, Jul. 2009. doi:10.1016/j.ipm.2009.03.002

[25] G. Douzas, F. Bacao, and F. Last, “Improving imbalanced learning through a heuristic oversampling method based on k-means and SMOTE,” *Inf. Sci.*, vol. 465, pp. 1–20, Oct. 2018. doi:10.1016/j.ins.2018.06.056

[26] J. H. Friedman, “Greedy function approximation: A gradient boosting machine,” *Ann. Statist.*, vol. 29, no. 5, pp. 1189–1232, Oct. 2001. doi:10.1214/aos/1013203451

[27] D. Micci-Barreca, “A preprocessing scheme for high-cardinality categorical attributes in classification and prediction problems,” *ACM SIGKDD Explor. Newsl.*, vol. 3, no. 1, pp. 27–32, Jul. 2001. doi:10.1145/507533.507538

[28] W. McKinney, “Data structures for statistical computing in Python,” in *Proceedings of the 9th Python in Science Conference (SciPy*), Austin, TX, 2010, pp. 56–61. doi:10.25080/Majora-92bf1922-00a

[29] C. R. Harris *et al.*, “Array programming with NumPy,” *Nature*, vol. 585, no. 7825, pp. 357–362, Sep. 2020. doi:10.1038/s41586-020-2649-2

[30] F. Pedregosa *et al.*, “Scikit-learn: Machine learning in Python,” *J. Mach. Learn. Res.*, vol. 12, no. 85, pp. 2825–2830, Oct. 2011.

[31] G. Lemaître, F. Nogueira, and C. K. Aridas, “Imbalanced-learn: A Python toolbox to tackle the curse of imbalanced datasets in machine learning,” *J. Mach. Learn. Res.*, vol. 18, no. 17, pp. 1–5, Jan. 2017.

[32] P. Geurts, D. Ernst, and L. Wehenkel, “Extremely randomized trees,” *Mach. Learn.*, vol. 63, no. 1, pp. 3–42, Apr. 2006. doi:10.1007/s10994-006-6226-1

[33] T. Chen and C. Guestrin, “XGBoost: A scalable tree boosting system,” in *Proceedings of the 22nd ACM SIGKDD International Conference on Knowledge Discovery and Data Mining*, San Francisco, CA, 2016, pp. 785–794. doi:10.1145/2939672.2939785

[34] G. Ke *et al.*, “LightGBM: A highly efficient gradient boosting decision tree,” in *Proceedings of the 31st International Conference on Neural Information Processing Systems*, Long Beach, CA, 2017, pp. 3149–3157.

[35] L. Prokhorenkova, G. Gusev, A. Vorobev, A. V. Dorogush, and A. Gulin, “CatBoost: Unbiased boosting with categorical features,” in *Proceedings of the 32nd International Conference on Neural Information Processing Systems*, Montréal, QC, 2018, pp. 6639–6649.

[36] T. Akiba, S. Sano, T. Yanase, T. Ohta, and M. Koyama, “Optuna: A next-generation hyperparameter optimization framework,” in *Proceedings of the 25th ACM SIGKDD International Conference on Knowledge Discovery & Data Mining*, Anchorage, AK, 2019, pp. 2623–2631. doi:10.1145/3292500.3330701

[37] J. Bergstra and Y. Bengio, “Random search for hyper-parameter optimization,” *J. Mach. Learn. Res.*, vol. 13, no. 10, pp. 281–305, Feb. 2012.

[38] H. He and E. A. Garcia, “Learning from imbalanced data,” *IEEE Trans. Knowl. Data Eng.*, vol. 21, no. 9, pp. 1263–1284, Sep. 2009. doi:10.1109/TKDE.2008.239

[39] S. M. Lundberg and S.-I. Lee, “A unified approach to interpreting model predictions,” in *Proceedings of the 31st International Conference on Neural Information Processing Systems*, Long Beach, CA, 2017, pp. 4768–4777.

[40] B. E. Strom *et al.,* “MITRE ATT&CK: Design and philosophy,” The MITRE Corporation, McLean, VA, Tech. Rep. MP180360, Jul. 2018.

[41] M.-L. Zhang and Z.-H. Zhou, “A review on multi-label learning algorithms,” *IEEE Trans. Knowl. Data Eng.*, vol. 26, no. 8, pp. 1819–1837, Aug. 2014. doi:10.1109/TKDE.2013.39

[42] R. Thomas, “LIEF - Library to Instrument Executable Formats,” *GitHub*, Apr. 2017. [Online]. Available: https://github.com/lief-project/LIEF

[43] C. Geng, S.-J. Huang, and S. Chen, “Recent advances in open set recognition: A survey,” *IEEE Trans. Pattern Anal. Mach. Intell.*, vol. 43, no. 10, pp. 3614–3631, Oct. 2021. doi:10.1109/TPAMI.2020.2981604